%% file: main.tex
\documentclass{IEEEoj}

\usepackage{amsmath,amssymb,amsfonts}
\usepackage{amsthm}
\usepackage{algorithmic}
\usepackage{graphicx}
\graphicspath{{fig/}}
\usepackage{booktabs}
\usepackage{tikz}
\usetikzlibrary{arrows.meta,positioning,calc,fit}
\usepackage{textcomp}
\usepackage{xcolor}
\usepackage{bm}
\usepackage{cite}
\usepackage[colorlinks=true,allcolors=black]{hyperref}
\hypersetup{pdftitle={Revisiting Leakage-Based Uplink Precoding Under 5G NR Constraints},
  pdfauthor={Hiroki Iimori, Taiki Kato, Chandan Pradhan, Naoki Ishikawa, Mark Harrison}}
\usepackage[acronym,nomain]{glossaries}
\glsdisablehyper

\AtBeginDocument{\definecolor{ojcolor}{cmyk}{0.93,0.59,0.15,0.02}}

\makeatletter
\newcommand{\ps@arxiv}{%
  \ps@empty
  \def\@oddfoot{\hfil\normalfont\small\thepage}%
  \let\@evenfoot\@oddfoot
}
\makeatother

\newacronym{fiveg}{5G}{fifth-generation}
\newacronym{sixg}{6G}{sixth-generation}
\newacronym{nr}{NR}{New Radio}
\newacronym{phy}{PHY}{physical layer}
\newacronym[longplural={user equipment},shortplural={UEs}]{ue}{UE}{user equipment}
\newacronym{gnb}{gNB}{next-generation NodeB}
\newacronym{csi}{CSI}{channel state information}
\newacronym{csirs}{CSI-RS}{channel-state-information reference signal}
\newacronym{srs}{SRS}{sounding reference signal}
\newacronym{sri}{SRI}{sounding reference signal resource indicator}
\newacronym{slnr}{SLNR}{signal-to-leakage-and-noise ratio}
\newacronym{sinr}{SINR}{signal-to-interference-plus-noise ratio}
\newacronym{olla}{OLLA}{outer-loop link adaptation}
\newacronym{mcs}{MCS}{modulation-and-coding scheme}
\newacronym{mmse}{MMSE}{minimum mean-square error}
\newacronym{gevd}{GEVD}{generalized eigenvalue decomposition}
\newacronym{svd}{SVD}{singular value decomposition}
\newacronym{tdd}{TDD}{time-division duplex}
\newacronym{ncb}{NCB}{non-codebook based}
\newacronym{ofdm}{OFDM}{orthogonal frequency-division multiplexing}
\newacronym{prb}{PRB}{physical resource block}
\newacronym{pusch}{PUSCH}{physical uplink shared channel}
\newacronym{dmrs}{DMRS}{demodulation reference signal}
\newacronym{dci}{DCI}{downlink control information}
\newacronym{pdcch}{PDCCH}{physical downlink control channel}
\newacronym{tpmi}{TPMI}{transmit precoder matrix indicator}
\newacronym{ipn}{IPN}{interference plus noise}
\newacronym{mimo}{MIMO}{multiple-input multiple-output}
\newacronym{mumimo}{MU-MIMO}{multi-user multiple-input multiple-output}
\newacronym{sls}{SLS}{system-level simulation}
\newacronym{ru}{RU}{resource utilization}
\newacronym{isd}{ISD}{inter-site distance}
\newacronym{ftp}{FTP}{file transfer protocol}
\newacronym{3gpp}{3GPP}{Third Generation Partnership Project}
\newacronym{tr}{TR}{Technical Report}
\newacronym{trp}{TRP}{transmission and reception point}
\newacronym{cpe}{CPE}{customer-premises equipment}
\newacronym{dl}{DL}{downlink}
\newacronym{ul}{UL}{uplink}
\newacronym{snr}{SNR}{signal-to-noise ratio}
\newacronym{nzpcsirs}{NZP-CSI-RS}{non-zero-power channel-state-information reference signal}
\newacronym{rf}{RF}{radio frequency}
\newacronym{qpsk}{QPSK}{quadrature phase-shift keying}
\newacronym{qam}{QAM}{quadrature amplitude modulation}
\newacronym{lte}{LTE}{Long-Term Evolution}
\newacronym{umi}{UMi}{Urban Micro}
\newacronym{uma}{UMa}{Urban Macro}
\newacronym{inf}{InF}{Indoor Factory}
\newacronym{sh}{SH}{sparse-high}
\newacronym{dh}{DH}{dense-high}
\newacronym{qr}{QR}{QR decomposition}

\newcommand{\C}{\mathbb{C}}

\newcommand{\vect}[1]{\bm{#1}}
\newcommand{\mat}[1]{\bm{#1}}
\newcommand{\herm}{^{\mathsf{H}}}
\newcommand{\trn}{^{\mathsf{T}}}

\newcommand{\Tr}{\operatorname{Tr}}
\newcommand{\Efb}{\mathbb{E}}
\newcommand{\frob}[1]{\lVert #1 \rVert_{\mathrm{F}}}
\newcommand{\Rs}{\mat{R}_{\mathrm{s}}}
\newcommand{\Rl}{\mat{R}_{\mathrm{l}}}
\newcommand{\W}{\mat{W}}
\newcommand{\Nt}{N_{\mathrm{t}}}
\newcommand{\Nr}{N_{\mathrm{r}}}
\newcommand{\alphaaff}{\alpha}
\newcommand{\betawh}{\beta}

\begin{document}
\pagestyle{arxiv}

\title{Revisiting Leakage-Based Uplink Precoding Under 5G NR Constraints}

\author{Hiroki Iimori\IEEEauthorrefmark{1},
Taiki Kato\IEEEauthorrefmark{2},
Chandan Pradhan\IEEEauthorrefmark{3},
Naoki Ishikawa\IEEEauthorrefmark{2}, and
Mark Harrison\IEEEauthorrefmark{4}}
\affil{Ericsson Research, Ericsson Japan, Yokohama 220-0012, Japan}
\affil{Yokohama National University, Yokohama 240-8501, Japan}
\affil{Ericsson Research, Ericsson, 164 40 Kista, Sweden}
\affil{Ericsson US, 6300 Legacy Drive, Plano, US}
\corresp{CORRESPONDING AUTHOR: Hiroki Iimori (e-mail: hiroki.iimori@ericsson.com).}
\authornote{Part of this work was carried out during T. Kato's internship at Ericsson Japan.}

\IEEEspecialpapernotice{\parbox{36pc}{\centering
  This work has been submitted to the IEEE for possible publication.
  Copyright may be transferred without notice, after which this version may no longer be accessible.}}

\begin{abstract}
Leakage-based uplink precoding is commonly designed using a signal-to-leakage-and-noise
ratio, whereas practical throughput depends on sounding, receiver-selected rank
and layers, discrete link adaptation, and interference-aware reception. This paper
examines whether a loaded generalized-eigenvector precoder remains preferable
among local precoding rules when these operations are modeled jointly. A
fifth-generation New Radio physical-layer-based system-level simulator evaluates
six outdoor and indoor deployments using reciprocity-based channel acquisition,
non-codebook sounding, practical channel estimation and aging, and linear
minimum mean-square-error reception. The proposed acquisition extension uses
reference signals from selected neighboring cells to obtain local leakage
information. We compare serving-only singular value decomposition, native
generalized eigenvalue decomposition, and affine and whitened covariance
constructions at fixed parameter settings. At 70\% resource utilization, both
weighted constructions outperform the generalized-eigenvector reference in the
reported mean and fifth-percentile user throughput across all four outdoor
scenarios. Relative to serving-only singular value decomposition, outdoor gains
reach 19\% in mean and 51\% in fifth-percentile throughput. In sparse macro
conditions, the generalized-eigenvector reference instead loses 8\% and 12\%,
respectively, while becoming competitive or best under strong indoor interference.
These empirical comparisons establish deployment-dependent performance among
the evaluated rules. They motivate explicit control of the signal--leakage
tradeoff in distributed uplink precoding, while leaving parameter adaptation,
causal separation of receiver effects, and throughput-optimal design open.
\end{abstract}


\maketitle
\thispagestyle{arxiv}

\glsresetall

\input{sections/introduction}
\input{sections/system_model}
\input{sections/problem_formulation}
\input{sections/proposed_method}
\input{sections/simulation_methodology}
\input{sections/results}
\input{sections/conclusion}

\bibliographystyle{IEEEtran}
\bibliography{refs}

\end{document}

%% file: sections/introduction.tex
\section{INTRODUCTION}
\label{sec:intro}

Dense multi-cell uplinks can be interference-limited, particularly with
uplink-heavy traffic and multi-antenna \glspl{ue}. These conditions motivate
interference-aware transmit processing for both \gls{fiveg} and future
\gls{sixg} systems.
The challenge grows as systems accommodate larger populations of intermittently
active \glspl{ue}~\cite{bockelmann2016mmtc,iimori2021grantfree}.
As deployments densify and multi-user spatial multiplexing becomes routine, the
signal a \gls{ue} transmits toward its serving access node also leaks
into neighboring cells, where it appears as inter-cell interference. Suppressing
this leakage can reduce interference at neighboring receivers, but the benefit
must be balanced against loss of serving-link gain and changes in scheduling
and transmission duration. Realizing such transmit-side
suppression, however, requires the transmitter to know, at least
approximately, the channels toward the cells it interferes with, and to act on
that knowledge within the tight signaling and link-adaptation constraints of a
practical air interface.

Prior work on interference-aware precoding falls into three implementation
classes. The first is centralized or network-coordinated: a coordinating
entity gathers network-wide instantaneous \gls{csi}, or at least global channel
statistics, and jointly computes and disseminates the transmit filters. This
class includes recent cell-free weighted-sum-rate designs in which a central processing unit
optimizes multi-antenna \gls{ue} uplink precoders by iterative weighted-\gls{mmse}
using global instantaneous \gls{csi} or network-wide channel
statistics~\cite{wang2023uplinkwmmse}. Statistical correlation-eigenbasis
precoding with centralized or large-scale-fading decoding~\cite{li2022weichselberger}
and coordinated multi-ground-station aerial-\gls{ue} interference
suppression~\cite{liu2019multibeamuav} are related network-assisted examples.
Joint downlink/uplink cell-free beamforming based on tensor decomposition
similarly relies on access points connected to a common processing unit through
unbounded fronthaul~\cite{ando2022userheterogeneous}.
Although such approaches provide useful network-utility benchmarks, they are not
close implementation alternatives to autonomous \gls{ue}-side precoding: their
information acquisition, joint computation, coordination, and precoder
dissemination requirements are precisely those avoided here. A second class is
iteratively distributed: local transceiver updates avoid collecting
instantaneous global \gls{csi} at one node, but repeated reciprocity or
bidirectional over-the-air training couples the network and incurs convergence
overhead~\cite{gouda2024combined}. The third class is one-shot local and
\gls{ue}-side: each transmitter computes its precoder directly from locally
available \gls{csi}, without a network optimization loop. The canonical multicell
uplink example is signal-to-generated-interference-plus-noise-ratio
(\gls{slnr}-type) precoding~\cite{lee2009uplink,sadek2007slnr},
which balances served-signal power against the power leaked to other receivers
and admits a closed-form generalized-eigenvector solution. This last class is the
practical starting point studied here. Subsequent work coupled this local beam
selection to distributed multicell scheduling~\cite{lee2012userselection} and
compared it with interference-aware rank and stream control under \gls{mmse}
reception and channel-estimation uncertainty~\cite{mahmood2015interferenceaware}.
In particular, \cite{mahmood2015interferenceaware} already uses an interference-dependent
weight to control stream count. Our contribution is therefore the evaluation
of local candidate bases within the specified \gls{nr} loop, rather than the
general idea of weighting an interference tradeoff. These studies add relevant
system components, but still judge the transmission
through achievable-rate abstractions rather than a \gls{nr} physical-layer and
served-throughput loop.

A feature shared by the dominant analytical literature, particularly the
centralized and one-shot-local classes, is that the precoder is derived and
evaluated against an analytical objective: a \gls{sinr},
weighted-sum-rate, or signal-to-leakage ratio, typically mapped to throughput
through the Shannon formula. Some iterative work explicitly accounts for
training overhead~\cite{gouda2024combined}, but the classical one-shot local
\gls{slnr}/\gls{gevd} operating point has not been tested through the detailed
\gls{nr} transmission chain considered here. Such objectives do not by themselves capture all operations that determine
delivered throughput. In a real system the achievable rate is governed by a
finite \gls{mcs} set with discrete link
adaptation~\cite{shin2011linkadaptation}, by
the selection of transmission rank and layers~\cite{3gpp38214}, by the structure and overhead of
the reference signals used for channel acquisition, whose cost has motivated
data-carrying reference-signal designs~\cite{endo2024datacarrying}, by
\gls{csi} reporting and quantization~\cite{love2008limitedfeedback}, by
channel aging~\cite{takahashi2024channeltracking},
and by a practical receiver that itself rejects residual
interference~\cite{ohwatari2011irc}. Whether a
precoder preferred by an idealized capacity objective remains the right fixed
choice once these constraints are imposed is therefore unresolved. More
precisely, our targeted survey did not identify a prior study that jointly tests
autonomous neighbor-aware \gls{ue} precoding through non-codebook sounding,
receiver-selected rank/\gls{sri}/\gls{mcs}, practical channel estimation and aging,
\gls{mmse} reception, scheduling, traffic, and served throughput. This bounded
distinction does not assert that no related uplink-precoding study exists. The
question is broader than finding another closed-form matrix: it is whether a
deployable system can safely fix its operating point at \gls{slnr}-type \gls{gevd},
or must instead expose the strength of interference suppression as an explicit
design variable.

We study this question in a \gls{fiveg} \gls{nr}
\gls{phy}-based, reciprocity-driven uplink.
The \gls{ue} estimates its downlink channel from downlink reference signals and, exploiting
\gls{tdd} reciprocity, computes an uplink transmit precoder that it
applies to its sounding reference signal; the receiver observes the sounded,
precoded channel and selects the transmission rank, the transmit layers, and the
\gls{mcs} from it before scheduling the data transmission. This \gls{ue}-side, sounding-based
operation, which is the uplink counterpart of reciprocity
beamforming~\cite{marzetta2010noncooperative,bjornson2017massive}, requires no
transmit-precoder feedback and is the natural vehicle for feedback-light
interference suppression. We generalize it so that the \gls{ue} forms its precoder not
only from the estimate of its serving channel but also from reciprocity estimates
of a measured set of non-serving channels, obtained from the downlink
reference signals of neighboring nodes. The \gls{ue} thereby suppresses the interference
it causes, using only locally measurable quantities and without any inter-node \gls{csi}
exchange. In signaling terms this is a single-step extension of \gls{nr} \gls{ncb}
uplink precoding: only the reception of non-serving \gls{csirs} is added, leaving the
sounding, rank/\gls{sri}, and link-adaptation procedures unchanged. In the cited \gls{nr} \gls{ncb} procedure, each sounding resource set has at most
one associated \gls{nzpcsirs} resource~\cite{3gpp38214}. The acquisition and joint
use of multiple neighbor-channel estimates considered here require additional
configuration support and are treated as a candidate capability for future systems.

The question is valuable regardless of the answer. If the \gls{slnr}/\gls{gevd}
precoder remains uniformly best among the evaluated local operating points, we
supply supporting system-level evidence; if a controlled alternative beats it,
then fixing the distributed design at the \gls{gevd} point is not robust. To test
this necessary condition for uniform optimality, we compare \gls{gevd}
against two algebraically distinct weighted constructions used as controlled
diagnostics: if both produce higher served throughput away from native \gls{gevd},
the conclusion is a missing design capability, namely explicit control of
suppression strength, rather than the identity of either construction. Such a
counterexample does not identify the global optimum; it exposes the broader open
problem of how to define and attain throughput-optimal
distributed uplink precoding under local-information, signaling, receiver, and
link-adaptation constraints.

The contributions of this paper are as follows.
\begin{itemize}
  \item \textbf{A \gls{fiveg} \gls{nr} \gls{phy}-based evaluation methodology.}
        We develop a \gls{sls} framework that realizes the \gls{nr} \gls{ncb} uplink physical-layer chain and evaluates \gls{ue}-side reciprocity uplink
        interference-suppressing precoding under the constraints that govern real
        throughput: sounding-based precoding, receiver-driven rank/layer and \gls{mcs}
        selection, quantized link adaptation, reference-signal acquisition with
        practical estimation, and linear \gls{mmse} reception.
  \item \textbf{A diagnostic framework for the suppression operating point.} We formulate the
        \gls{ue} precoder as a function of reciprocity estimates of both the serving
        channel and a locally measured set of non-serving (leakage) channels, and
        compare serving-only \gls{svd} and leakage-based \gls{gevd} with two parameterized
        probe families (affine and whitened). Their distinct algebraic forms test
        whether the result depends on a particular construction or on the shared
        ability to control suppression strength.
  \item \textbf{A cross-scenario system-design insight.} Across six deployment scenarios (\gls{umi} and \gls{uma} at
        two \glspl{isd}, and two indoor-factory layouts), the canonical \gls{slnr}/\gls{gevd}
        precoder is not uniformly best among the evaluated local rules: it is outperformed by the alternative
        operating points in all four outdoor scenarios and falls below even the
        interference-agnostic \gls{svd} at moderate load and in sparse deployments, while
        remaining competitive in the strongly interfering indoor cases. The results support
        condition-dependent suppression. At $70\%$ resource utilization, the fixed diagnostic settings provide outdoor
        gains over \gls{svd} of up to $19\%$ in mean and $51\%$ in cell-edge throughput.
        At moderate load they stay within about $2\%$ of \gls{svd} where
        interference is weak, which motivates follow-up work on the objective, sufficient
        local statistics, and adaptation rule for throughput-optimal distributed multicell
        uplink precoding.
\end{itemize}

The remainder of the paper is organized as follows.
Section~\ref{sec:sysmodel} describes the system model and the reciprocity uplink;
Section~\ref{sec:problem} formulates the precoding problem and the candidate
objectives; Section~\ref{sec:method} characterizes the evaluated operating points
and their properties;
and Sections~\ref{sec:methodology}--\ref{sec:conclusion} describe the
simulation methodology, results, and conclusions.

%% file: sections/system_model.tex
\section{SYSTEM MODEL}
\label{sec:sysmodel}

We consider the uplink of a multi-cell \gls{tdd} network using a \gls{fiveg} \gls{nr}
\gls{phy}-based transmission chain. The precoder follows \gls{nr} \gls{ncb} signaling,
sounding and reference-signal procedures, with receiver-driven link adaptation
and up to eight sounded directions under the Release 18 capability described below. The complete loop is shown in
Fig.~\ref{fig:signaling}; it follows the \gls{nr}
\gls{ncb} procedure~\cite{3gpp38214,dahlman20205g}, augmented by
acquisition of \glspl{csirs} from selected non-serving
cells (highlighted), which supplies the
leakage information the interference-aware precoder needs. We describe each stage
in turn and, at the end of the section, isolate the two features of the loop that
decouple served throughput from any closed-form capacity expression.
Table~\ref{tab:notation} summarizes the notation used throughout.

\input{sections/fig_signaling}

\begin{table}[t]
\centering
\caption{Notation}
\label{tab:notation}
\footnotesize
\begin{tabular}{@{}l p{0.68\columnwidth}@{}}
\hline
Symbol & Meaning \\
\hline
$\mathcal{G},\mathcal{K}$ & sets of \glspl{gnb} and \glspl{ue} \\
$\Nt,\Nr$ & UE transmit / gNB receive antenna ports \\
$g(k),\ \mathcal{M}_k$ & serving gNB / measured non-serving set of UE~$k$ \\
$r_k,\ L_k$ & transmission rank / number of configured \gls{srs} resources \\
$n,\ b(n)$ & subcarrier index / precoding subband containing $n$ \\
$\mathcal{N}_b,\ \mathcal{N}_k$ & subcarriers in subband~$b$ / allocated to \gls{ue}~$k$ \\
$\mat{H}_{g,k}[n]$ & \gls{ul} channel UE~$k\!\to\!$gNB~$g$; $\in\C^{\Nr\times\Nt}$ \\
$\widehat{\mat{H}}^{\mathrm{dl}}_{g,k}[n]$ & \gls{dl} CSI-RS channel estimate \\
$\widehat{\mat{H}}^{\mathrm{ul}}_{g,k}[n]$ & reciprocity-derived \gls{ul} channel estimate \\
$\mat{U}_k[b]$ & candidate precoding-basis matrix; $\in\C^{\Nt\times\Nt}$ \\
$\W_k[b]$ & effective rank-$r_k$ precoder; $\frob{\W_k[b]}\!=\!1$ \\
$\mat{P}^{\mathrm{SRI}}_k$ & \gls{sri} selection matrix; $\in\{0,1\}^{\Nt\times r_k}$ \\
$T_{\mathrm{csi}},T_{\mathrm{srs}}$ & CSI-RS / SRS periodicity (slots) \\
$\widehat{\mat{R}}_{\mathrm{I+N}}[n]$ & desired-symbol-power-normalized \gls{ipn} covariance \\
$\Rs,\Rl^{0},\Rl$ & intended / leakage / loaded-leakage covariances \\
$\eta$ & leakage-domain loading fraction \\
$\alphaaff,\betawh$ & Affine tradeoff weight / Whitened exponent \\
$\sigma^2$ & thermal-noise power per subcarrier \\
\hline
\end{tabular}
\end{table}

\subsection{NETWORK, CARRIER, AND FRAME STRUCTURE}
\label{sec:sysmodel:network}

The network comprises a set $\mathcal{G}$ of \glspl{gnb} and a set
$\mathcal{K}$ of single-panel \glspl{ue}. Each \gls{gnb} has $\Nr$ receive antenna ports and
each \gls{ue} has $\Nt$ transmit antenna ports; both are left arbitrary here and fixed
in Section~\ref{sec:methodology}. Every \gls{ue}~$k$ is associated with a serving \gls{gnb}
$g(k)\in\mathcal{G}$. The carrier uses \gls{ofdm} with subcarrier spacing $\Delta f$
over $N_{\mathrm{BW}}$ \glspl{prb} of $12$ subcarriers each. Time is organized into slots of $14$ \gls{ofdm}
symbols, and a \gls{tdd} pattern designates
each slot as downlink~(D) or uplink~(U). In an uplink slot the serving \gls{gnb} schedules
the \gls{pusch} for \glspl{ue} that currently have buffered data,
while \gls{srs} is transmitted periodically
(every $T_{\mathrm{srs}}$ slots, $T_{\mathrm{srs}}=10$ here) by the \glspl{ue} configured to
sound.

\subsection{UPLINK SIGNAL MODEL}
\label{sec:sysmodel:signal}

On subcarrier~$n$ of an uplink slot, let $\mathcal{A}_n$ be the set of \glspl{ue} active
on it and $\mathcal{N}_k$ the subcarriers allocated to \gls{ue}~$k$ in that slot.
\Gls{ue}~$k\in\mathcal{A}_n$ transmits $r_k$ spatial layers with data symbols
$\vect{x}_k[n]\in\C^{r_k}$. Let $p_k[n]$ be their common symbol variance before
the unit-Frobenius precoder on subcarrier $n$, so that
\begin{align}
  \Efb[\vect{x}_k[n]\vect{x}_k[n]\herm]
    &=p_k[n]\mat{I}_{r_k}, \label{eq:txpower_sc}\\
  \Efb\!\left[\sum_{n\in\mathcal{N}_k}
    \vect{x}_k[n]\vect{x}_k[n]\herm\right]
    &=P_k\mat{I}_{r_k}, \label{eq:txpower}
\end{align}
where $\sum_{n\in\mathcal{N}_k}p_k[n]=P_k$. Because the normalized precoder
splits this variance across its columns, $p_k[n]$ is also the total radiated
power on subcarrier~$n$, not a separate power budget for every layer. The symbols are transmitted
through a transmit precoder $\W_k[b]\in\C^{\Nt\times r_k}$ that is constant
within the precoding subband~$b$ containing subcarrier~$n$ and has unit Frobenius
norm, $\frob{\W_k[b]}=1$. Consequently, the power summed over the allocated
subcarriers is
\begin{align}
  \Efb\!\left[\sum_{n\in\mathcal{N}_k}
    \lVert\W_k[b(n)]\vect{x}_k[n]\rVert^2\right]
    &=\sum_{n\in\mathcal{N}_k}p_k[n]
      \frob{\W_k[b(n)]}^2 \notag\\
    &=\sum_{n\in\mathcal{N}_k}p_k[n]=P_k,
\end{align}
which is independent of the
selected rank; the per-layer split is carried by the (equal) column norms of
$\W_k$. As detailed in Sections~\ref{sec:sysmodel}-\ref{sec:sysmodel:srs}
and~\ref{sec:sysmodel}-\ref{sec:sysmodel:pusch}, $\W_k[b]$ contains the directions selected by the
receiver through the \gls{sri}. The signal received by
\gls{gnb}~$g$ is
\begin{multline}
  \label{eq:rxsignal}
  \vect{y}_g[n] = \mat{H}_{g,k}[n]\,\W_k[b(n)]\,\vect{x}_k[n] \\
  + \sum_{j\in\mathcal{A}_n\setminus\{k\}}
      \mat{H}_{g,j}[n]\,\W_j[b(n)]\,\vect{x}_j[n]
  + \vect{z}_g[n],
\end{multline}
where $\mat{H}_{g,j}[n]\in\C^{\Nr\times\Nt}$ is the uplink channel from \gls{ue}~$j$ to
\gls{gnb}~$g$ and $\vect{z}_g[n]\sim\mathcal{CN}(\vect{0},\sigma^2\mat{I})$ is thermal
noise. The interference term collects both intra-cell contributions
(co-scheduled \glspl{ue} in cell~$g$) and inter-cell contributions (\glspl{ue} served by
other \glspl{gnb}); it is the latter that transmit-side leakage suppression targets.

\subsection{DOWNLINK REFERENCE SIGNALS AND RECIPROCITY CSI}
\label{sec:sysmodel:csirs}

Channel knowledge at the \gls{ue} is acquired from periodic downlink reference signals
under \gls{tdd} reciprocity; no uplink channel feedback is used.

Serving \gls{csirs}. The serving \gls{gnb} $g(k)$ transmits a
\gls{nzpcsirs} with period $T_{\mathrm{csi}}$ slots. From it, \gls{ue}~$k$ estimates the
downlink channel $\widehat{\mat{H}}^{\mathrm{dl}}_{g(k),k}[n]\in\C^{\Nt\times\Nr}$
per subband. By \gls{tdd} reciprocity the \gls{ue} forms the uplink-channel estimate
\begin{equation}
  \label{eq:reciprocity}
  \widehat{\mat{H}}^{\mathrm{ul}}_{g(k),k}[n]
  = \bigl(\widehat{\mat{H}}^{\mathrm{dl}}_{g(k),k}[n]\bigr)\trn .
\end{equation}
The true channel $\mat{H}_{g(k),k}[n]$ in \eqref{eq:rxsignal} remains distinct
from this estimate because reference-signal estimation error and channel aging
are included. Equation~\eqref{eq:reciprocity} assumes ideal radio-channel
reciprocity; residual \gls{rf}-chain
mismatch requires reciprocity calibration~\cite{rogalin2014reciprocity},
whose effect is outside the present evaluation.

Non-serving \gls{csirs} (the one added step). In addition, \gls{ue}~$k$ measures
\gls{csirs} from a set $\mathcal{M}_k\subseteq\mathcal{G}\setminus\{g(k)\}$ of
non-serving nodes. In the modeled configuration, cells reuse their periodic \gls{csirs}, with
frequency/code separation and a configurable reuse factor. Under this assumed
reference-signal allocation, the \gls{ue} can estimate the downlink channels from
neighboring \glspl{gnb} without additional reference-signal transmissions. A node $m$ is admitted to
$\mathcal{M}_k$ by the pathloss-based neighbor-selection rule used in the
system-level simulator; this captures the practical
fact that only sufficiently strong neighboring nodes are useful leakage targets. The reciprocity leakage
estimate is $\widehat{\mat{H}}^{\mathrm{ul}}_{m,k}[n]
=(\widehat{\mat{H}}^{\mathrm{dl}}_{m,k}[n])\trn$,
$m\in\mathcal{M}_k$. This is the proposed acquisition extension to the \gls{nr} \gls{ncb} loop
(Fig.~\ref{fig:signaling}). It requires neighbor-measurement configuration and
additional \gls{ue} processing. Under the assumed reuse of existing references,
it adds neither inter-node \gls{csi} exchange nor reference-signal transmissions;
this is not a claim of zero configuration or processing overhead.

Practical reference-signal estimation noise and mobility-induced channel aging between
reference-signal acquisition and data transmission are included in the evaluation.
The mobility setting is specified in Section~\ref{sec:methodology}. Residual
reciprocity-calibration error is not modeled.

\subsection{PRECODED SOUNDING ON NON-CODEBOOK SRS RESOURCES}
\label{sec:sysmodel:srs}

From the reciprocity estimates the \gls{ue} forms, per precoding subband~$b$, a
candidate basis
$\mat{U}_k[b]=[\vect{u}_{k,1}[b],\dots,\vect{u}_{k,\Nt}[b]]$ (the precoder rules
are the subject of Sections~\ref{sec:problem}--\ref{sec:method}). Following \gls{nr} \gls{ncb},
the network configures $L_k\le\Nt$ single-port \gls{srs}
resources~\cite{3gpp38214,3gpp38211}. The \gls{ue} maps direction $\ell$ to resource $\ell$,
and transmits
each using the prescribed \gls{nr} sounding sequence on a comb
structure (comb factor $K_{\mathrm{TC}}$) with periodicity $T_{\mathrm{srs}}$.
\gls{nr} Release 18 supports as many as eight non-codebook \gls{srs} resources per
resource set, subject to \gls{ue} capability; accordingly, the
evaluation uses the \gls{nr} \gls{phy} procedure with as many as eight sounded directions for the
eight-antenna \gls{ue} configuration~\cite{3gpp38214,3gpp38211}. We leave $L_k$ arbitrary in
this section and fix it in Section~\ref{sec:methodology}. The $\ell$-th precoded \gls{srs} received
by the serving \gls{gnb} on subcarrier~$n$ is
\begin{equation}
  \label{eq:srs}
  \vect{y}^{\mathrm{srs}}_{g(k),\ell}[n]
    = \mat{H}_{g(k),k}[n]\,\vect{u}_{k,\ell}[b(n)]\,s_{k,\ell}[n]
      + \text{noise}+\text{intf},
\end{equation}
where $s_{k,\ell}[n]$ is the \gls{srs} sequence. By estimating the effective per-port
channel $\mat{H}_{g(k),k}[n]\vect{u}_{k,\ell}[b(n)]\in\C^{\Nr}$ for each
$\ell=1,\dots,L_k$, the
\gls{gnb} observes the sounded channel as shaped by the \gls{ue}'s interference-aware
precoder, without knowing $\mat{U}_k$ itself. The \gls{gnb} also estimates the
interference-plus-noise covariance from the \gls{srs} reception. In \gls{ncb} the precoding
therefore remains transparent to the \gls{gnb}, and it may be frequency-selective
across subbands even though, as we describe next, the resulting rank and port
selection are signaled for the allocation.

\subsection{RECEIVER-DRIVEN RANK, SRI, AND MCS SELECTION}
\label{sec:sysmodel:sri}

From the precoded \gls{srs} the serving \gls{gnb} performs receiver-driven link adaptation in
two steps.

\subsubsection{Rank and SRI}
Across the scheduled subcarriers, the \gls{gnb} jointly selects a rank
$r_k\in\{1,\dots,\min(L_k,\Nt,\Nr)\}$ and a subset of $r_k$ \gls{srs} resources
to maximize a receiver-side throughput metric using, e.g., aggregate
post-equalization \gls{sinr} under the \gls{mmse} receiver of
Section~\ref{sec:sysmodel}-\ref{sec:sysmodel:pusch}. The selected subset is the \gls{sri}. Consistent with \gls{nr}, the rank and \gls{sri} are chosen wideband:
a single subset of precoded directions is signaled for the whole allocation, even
though the precoder $\mat{U}_k[b]$ underlying those directions varies per subband.
A precoder that weakens a layer over part of the band can therefore cause the
\gls{gnb} to lower the rank for the allocation. This receiver-driven rank
reduction is distinct from the unconstrained quotient degeneracy analyzed in
Section~\ref{sec:problem}-\ref{sec:problem:candidates}.

\subsubsection{MCS}
From the post-equalization \gls{sinr} of the selected ports the \gls{gnb} chooses a
modulation-and-coding scheme from the \gls{nr} \gls{mcs} table (\gls{qpsk}
to $256$-\gls{qam}, discrete
code rates)~\cite{3gpp38214}, targeting a fixed block-error rate. The \gls{sri} and \gls{mcs}
are carried in \gls{dci} on the \gls{pdcch}~\cite{3gpp38212,3gpp38213}. Note that in \gls{ncb} the \gls{gnb} signals no
\gls{tpmi}; it only
indicates which already-precoded \gls{srs} resources to use.

\subsection{PUSCH TRANSMISSION AND MMSE RECEPTION}
\label{sec:sysmodel:pusch}

On receiving the \gls{sri} and \gls{mcs} grant, \gls{ue}~$k$ transmits \gls{pusch}
on the selected directions. Let the \gls{sri}-specific matrix
$\mat{P}^{\mathrm{SRI}}_k$ select those columns and set
$\widetilde{\W}_k[b]=\mat{U}_k[b]\mat{P}^{\mathrm{SRI}}_k$.
Normalization after rank and \gls{sri} selection gives
$\W_k[b]=\widetilde{\W}_k[b]/\frob{\widetilde{\W}_k[b]}$.
The transmitted signal on subcarrier~$n$ is
\begin{equation}
  \label{eq:pusch}
  \vect{t}_k[n] = \W_k[b(n)]\,\vect{x}_k[n] .
\end{equation}
The \gls{dmrs} is transmitted on the same precoded layers. After division by the
known pilot symbol, including its amplitude, let
$\widehat{\mat{E}}_k[n]\in\C^{\Nr\times r_k}$ denote the \gls{dmrs}-derived
estimate of the effective channel
$\mat{H}_{g(k),k}[n]\W_k[b(n)]$. It contains no $\sqrt{p_k[n]}$ factor. Let
$\widehat{\mat{R}}_{\mathrm{I+N}}^{\mathrm{phys}}[n]$ be the physical covariance
estimated from the received \gls{dmrs} residuals after subtracting the
reconstructed desired-layer \gls{dmrs} contribution. The residual therefore
contains cochannel interference, receiver noise, and reconstruction error. Define
$\widehat{\mat{R}}_{\mathrm{I+N}}[n]
=\widehat{\mat{R}}_{\mathrm{I+N}}^{\mathrm{phys}}[n]/p_k[n]$.
The linear \gls{mmse} combiner~\cite{winters1984optimum,ohwatari2011irc} is then
\begin{equation}
  \label{eq:mmse}
  \begin{aligned}
  \mat{G}_k[n]
    &=p_k[n]\widehat{\mat{E}}_k[n]\herm
      \bigl(p_k[n]\widehat{\mat{E}}_k[n]\widehat{\mat{E}}_k[n]\herm
      +\widehat{\mat{R}}_{\mathrm{I+N}}^{\mathrm{phys}}[n]\bigr)^{-1}\\
    &=\widehat{\mat{E}}_k[n]\herm
      \bigl(\widehat{\mat{E}}_k[n]\widehat{\mat{E}}_k[n]\herm
      +\widehat{\mat{R}}_{\mathrm{I+N}}[n]\bigr)^{-1}.
  \end{aligned}
\end{equation}
Thus, the first line retains $p_k[n]$; it cancels only in the
desired-power-normalized second line. The recovered symbols are
$\hat{\vect{x}}_k[n]=\mat{G}_k[n]\,\vect{y}_{g(k)}[n]$. The \gls{mmse} receiver already accounts
for spatially coloured inter-cell interference through its estimated covariance, so
transmit-side suppression is
complementary to receiver processing. We return to this point in
Section~\ref{sec:method}. The covariance-weighted filter has the same structure
for uplink reception at the \gls{gnb} as in the classical and downlink
formulations of~\cite{winters1984optimum,ohwatari2011irc}.

\subsection{CONSTRAINTS THE PRECODER MUST RESPECT}
\label{sec:sysmodel:flow}

Fig.~\ref{fig:signaling} summarizes the eight-step loop. Two of its features
define constraints under which the precoder operates and distinguish
this study from a capacity analysis.

First, the precoder enters throughput only indirectly. It shapes the sounded
channel, from which the receiver chooses, discretely and wideband, the rank, the
\gls{srs} ports, and a quantized \gls{mcs}. A precoder change can affect both the selected transmission format and the
block-error probability at a fixed format. Crossing a rank or \gls{mcs}
boundary can amplify its effect, while a smaller \gls{sinr} change can still
alter retransmissions and delivered throughput.

Second, the receiver already suppresses residual interference via \gls{mmse} combining
\eqref{eq:mmse}. Transmit-side suppression is therefore not a substitute for
receiver processing but an addition to it, and the two can overlap: leakage the
receiver would have rejected anyway is suppressed at the cost of the \gls{ue}'s own
served signal.

Both features decouple the achievable throughput from any closed-form
signal-to-interference or signal-to-leakage expression, and both are realized
faithfully in the evaluation of Section~\ref{sec:methodology}.

%% file: sections/fig_signaling.tex
\begin{figure*}[t]
\centering
\begin{tikzpicture}[
    >={Stealth[length=2.2mm]},
    font=\footnotesize,
    lifeline/.style={dashed, gray},
    actor/.style={draw, thick, rounded corners=1pt, fill=black!5,
                  minimum height=6mm, minimum width=22mm, align=center},
    proc/.style={draw, fill=white, rounded corners=1pt, align=center,
                 inner sep=2.5pt, font=\scriptsize},
    msg/.style={->, thick},
    newmsg/.style={->, thick, dashed, red!70!black},
    mlabel/.style={above, font=\scriptsize, midway},
    nlabel/.style={above, font=\scriptsize, midway, red!70!black},
  ]

  \def\xS{1.8}
  \def\xU{8.0}
  \def\xN{14.2}
  \def\ytop{0}
  \def\ybot{-10.5}

  \node[actor] (S) at (\xS,\ytop) {Serving gNB\\$g(k)$};
  \node[actor] (U) at (\xU,\ytop) {UE $k$};
  \node[actor] (N) at (\xN,\ytop) {Non-serving gNBs\\$m\in\mathcal{M}_k$};

  \draw[lifeline] (\xS,-0.35) -- (\xS,\ybot);
  \draw[lifeline] (\xU,-0.35) -- (\xU,\ybot);
  \draw[lifeline] (\xN,-0.35) -- (\xN,\ybot);

  \draw[msg] (\xS,-1.2) -- node[mlabel]{NZP-CSI-RS (serving), period $T_{\mathrm{csi}}$} (\xU,-1.2);
  \draw[newmsg] (\xN,-2.2) -- node[nlabel]{CSI-RS (selected non-serving nodes) [new]} (\xU,-2.2);

  \node[proc, text width=42mm] (Uproc) at (\xU,-3.5)
    {Reciprocity $\Rightarrow$ $(\Rs,\Rl)$ (Sec.~III);\\
     precoder directions $\mat{U}_k[b]$ per subband (Sec.~IV)};

  \draw[msg] (\xU,-5.0) -- node[mlabel, align=center]
     {precoded SRS: $L_k\!\le\!\Nt$ single-port\\resources, one per direction (NCB)} (\xS,-5.0);

  \node[proc, text width=46mm] (Sproc) at (\xS,-6.3)
    {estimate $\mat{H}_{g(k),k}\mat{U}_k$ and intf.\ cov.;\\
     select rank $r_k$, SRI (wideband), MCS};

  \draw[msg] (\xS,-7.6) -- node[mlabel]{DCI: SRI $+$ MCS (PDCCH)} (\xU,-7.6);
  \draw[msg] (\xU,-8.9) -- node[mlabel, align=center]
     {PUSCH $+$ DMRS on $r_k$\\selected precoded layers} (\xS,-8.9);

  \node[proc, text width=30mm] (Sdec) at (\xS,-10.1)
    {decode: MMSE (Sec.~\ref{sec:sysmodel}-\ref{sec:sysmodel:pusch})};

\end{tikzpicture}
\caption{Signaling loop for UE-side reciprocity-based, interference-aware
uplink precoding. The chain follows NR non-codebook (NCB) uplink, augmented by
the highlighted acquisition step: UE~$k$ additionally receives CSI-RS from a measured
set $\mathcal{M}_k$ of non-serving gNBs to form the leakage covariance $\Rl$.
The UE computes a basis of precoded directions and sounds them on
single-port SRS resources; the serving gNB selects the transmission rank, the
SRS resource indicator (SRI), and the MCS from the precoded sounded
channel, and no transmit precoder is fed back to the UE. Time flows downward.}
\label{fig:signaling}
\end{figure*}
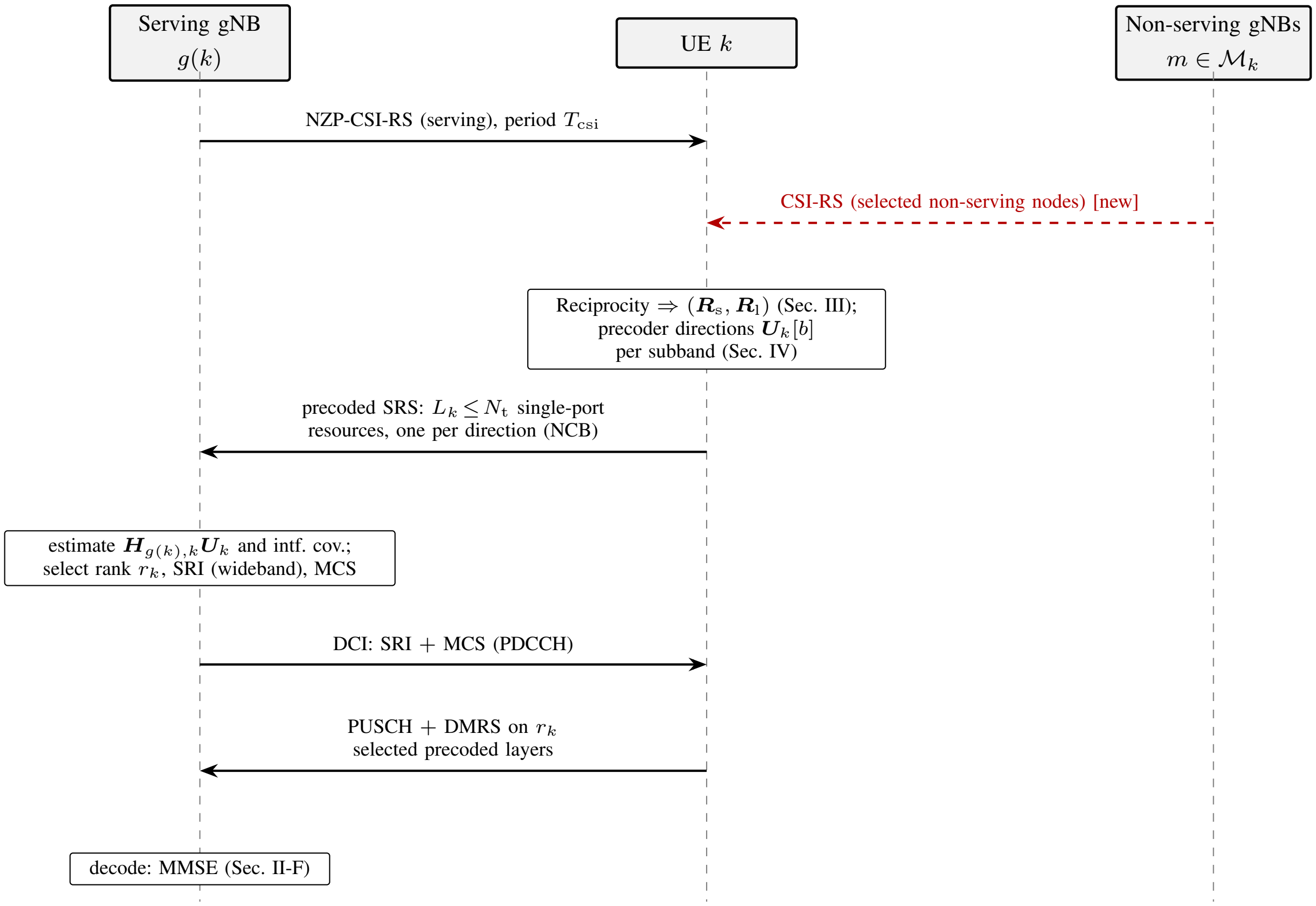

%% file: sections/problem_formulation.tex
\section{PROBLEM FORMULATION}
\label{sec:problem}

\subsection{RECIPROCITY COVARIANCES}
\label{sec:problem:cov}

The precoder of \gls{ue}~$k$ is built from two second-order statistics computed from the
reciprocity estimates of Section~\ref{sec:sysmodel}-\ref{sec:sysmodel:csirs}. To reduce estimation-noise
variance and to match the frequency granularity of the precoding subband, the
statistics are averaged over the set $\mathcal{N}_b$ of subcarriers in precoding
subband~$b$. We drop the \gls{ue} index~$k$ and subband index~$b$ where clear from
context.

The intended-signal covariance aggregates the serving uplink channel over the
subband,
\begin{equation}
  \label{eq:Rs}
  \Rs \;=\; \frac{1}{|\mathcal{N}_b|}\sum_{n\in\mathcal{N}_b}
            \widehat{\mat{H}}^{\mathrm{ul}}_{g(k),k}[n]\herm
            \widehat{\mat{H}}^{\mathrm{ul}}_{g(k),k}[n]
      \;\in\;\C^{\Nt\times\Nt},
\end{equation}
and the leakage covariance aggregates, over the measured non-serving set, the
channels into which the \gls{ue} leaks,
\begin{equation}
  \label{eq:Rl0}
  \Rl^{0} \;=\; \sum_{m\in\mathcal{M}_k}\frac{1}{|\mathcal{N}_b|}
                \sum_{n\in\mathcal{N}_b}
                \widehat{\mat{H}}^{\mathrm{ul}}_{m,k}[n]\herm
                \widehat{\mat{H}}^{\mathrm{ul}}_{m,k}[n]
      \;\in\;\C^{\Nt\times\Nt}.
\end{equation}
Both matrices are Hermitian positive semidefinite. For any transmit direction
$\vect{w}\in\C^{\Nt}$ they have a direct physical meaning on the subband,
\begin{align}
  \label{eq:sigpow}
  \vect{w}\herm\Rs\vect{w}
    &= \frac{1}{|\mathcal{N}_b|}\sum_{n\in\mathcal{N}_b}
       \big\lVert\widehat{\mat{H}}^{\mathrm{ul}}_{g(k),k}[n]\,\vect{w}\big\rVert^2 , \\
  \label{eq:leakpow}
  \vect{w}\herm\Rl^{0}\vect{w}
    &= \sum_{m\in\mathcal{M}_k}\frac{1}{|\mathcal{N}_b|}\sum_{n\in\mathcal{N}_b}
       \big\lVert\widehat{\mat{H}}^{\mathrm{ul}}_{m,k}[n]\,\vect{w}\big\rVert^2 ,
\end{align}
namely the estimated subband-averaged served-signal power at the serving \gls{gnb}
and the estimated total power leaked into the measured non-serving nodes,
respectively.

Because \eqref{eq:Rl0} counts only leakage and omits the background against which
that leakage must be judged, we add a regularization term proportional to the
per-antenna intended-signal power,
\begin{equation}
  \label{eq:Rl}
  \Rl \;=\; \Rl^{0} \;+\; \eta\,\frac{\Tr(\Rs)}{\Nt}\,\mat{I}_{\Nt},
  \qquad \eta \ge 0 .
\end{equation}
This is diagonal loading in the leakage domain. For the inverse-based
constructions evaluated here, we use $\eta>0$ and assume $\Tr(\Rs)>0$. The loading level
$\eta\,\Tr(\Rs)/\Nt$ scales with the serving-channel power and dominates as
leakage vanishes. It is small relative to leakage only when the latter exceeds
this signal-relative floor. The
factor $\eta$ sets it as a fraction of the operating signal power rather
than the calibrated thermal-noise power. Positive $\eta$ and
$\Tr(\Rs)>0$ ensure invertibility and an isotropic limiting leakage covariance
as leakage vanishes (Section~\ref{sec:method}-\ref{sec:method:reversion}).
The loading regularizes the design; it does not guarantee preservation of
served-signal power or throughput.
It is therefore a robustness floor, not a model of the calibrated receiver-noise
covariance; the resulting generalized-eigenvector reference is \gls{slnr}-type
rather than a literal substitution of thermal noise into the classical \gls{slnr}.

The estimates enter \eqref{eq:Rs}--\eqref{eq:Rl0} only through these covariances.
Moreover, a common per-\gls{ue} transmit-power factor multiplies $\Rs$, $\Rl^{0}$, and the
loading term identically, so it scales the pair $(\Rs,\Rl)$ by a common constant; as
every candidate below is invariant to such a common scaling, the estimates may be
stored unscaled, as noted in Section~\ref{sec:sysmodel}-\ref{sec:sysmodel:csirs}.

\subsection{DESIGN OBJECTIVE AND ITS NON-CLOSED-FORM NATURE}
\label{sec:problem:objective}

The quantity of ultimate interest is the network's served uplink throughput under
the transmission loop of Section~\ref{sec:sysmodel}-\ref{sec:sysmodel:flow}. Let
$\mathcal{E}_k$ and $\mathcal{I}_k$ collect, respectively, the desired and
interfering products $\mat{H}_{g(k),j}[n]\W_j[b(n)]$ over scheduled subcarriers
and active \glspl{ue}. The delivered rate is
\begin{equation}
  \label{eq:rate}
  R_k \;=\; \Phi\!\left(\mathcal{E}_k,\mathcal{I}_k,\sigma^2\right),
\end{equation}
where the map $\Phi(\cdot)$ subsumes the \gls{sri}-based port selection
(Section~\ref{sec:sysmodel}-\ref{sec:sysmodel:sri}), the quantized \gls{mcs} link adaptation, the \gls{dmrs}-based
channel re-estimation, and the \gls{mmse} detection
(Section~\ref{sec:sysmodel}-\ref{sec:sysmodel:pusch}). For compactness, the scheduled subcarriers,
the power coefficients $\{p_j[n]\}$ fixed by the open-loop power-control policy,
traffic state, sounding observations, and link-adaptation history are implicit
arguments of $\Phi$; they are evaluated rather
than optimized in \eqref{eq:netobj}. Crucially, $\Phi$ is not a Shannon
capacity: it is a discrete, quantized, receiver-dependent map, and the precoders
$\{\W_j[\cdot]\}_{j\neq k}$ of interfering \glspl{ue} enter through the same loop, coupling all
\glspl{ue} across cells. Consequently, the network objective
\begin{equation}
  \label{eq:netobj}
  \begin{aligned}
    \max_{\{\W_k[\cdot]\}_{k\in\mathcal{K}}}\quad
      &\sum_{k\in\mathcal{K}} R_k \\
    \text{s.t.}\quad &\frob{\W_k[b]}=1,\quad
      r_k\le\min(\Nt,\Nr),\quad \forall\,k,b.
  \end{aligned}
\end{equation}
is not separable across \glspl{ue}; no closed-form per-\gls{ue} solution is available
for the modeled transmission loop. This is the
central difficulty our study confronts: rather than optimize a tractable surrogate of
\eqref{eq:netobj}, we restrict each \gls{ue} to a local precoder rule driven by its
covariances $(\Rs,\Rl)$ and compare the resulting served-throughput metrics in system-level simulation.
The fixed-resource-utilization comparisons below characterize operating points;
they do not solve \eqref{eq:netobj} at a common traffic state.

\subsection{CANDIDATE PRECODERS AS SIGNAL-VERSUS-LEAKAGE OPERATING POINTS}
\label{sec:problem:candidates}

Because the transmission rank is selected by the receiver, not the \gls{ue}
(Section~\ref{sec:sysmodel}-\ref{sec:sysmodel:sri}), every per-\gls{ue} rule we consider returns a
basis of transmit directions
$\mat{U}=[\vect{u}_1,\dots,\vect{u}_{\Nt}]\in\C^{\Nt\times\Nt}$. The \gls{ue} sounds all
$\Nt$ precoded ports in the evaluated configuration; the \gls{gnb} jointly selects
the rank and $r$ directions. Thus, $\W$ is the unit-Frobenius normalization of
$\mat{U}\mat{P}^{\mathrm{SRI}}$. Each
direction carries a signal and a leakage quadratic,
\begin{equation}
  \label{eq:layerquad}
  q_{\mathrm{s},\ell} \;=\; \vect{u}_\ell\herm\Rs\vect{u}_\ell ,
  \qquad
  q_{\mathrm{l},\ell} \;=\; \vect{u}_\ell\herm\Rl\vect{u}_\ell ,
  \qquad \ell=1,\dots,\Nt .
\end{equation}
The rules differ in how their direction sets trade
$\{q_{\mathrm{s},\ell}\}$ against $\{q_{\mathrm{l},\ell}\}$;
eigenvalue ordering at the \gls{ue} does not constrain the transmitted subset because the
\gls{gnb} can indicate any sounded combination through the \gls{sri}.

For the \gls{svd}, Affine, and Whitened candidates, we use mutually orthogonal,
equal-power layers as a design choice. This makes the transmit covariance
$\W\W\herm$ is proportional to a rank-$r$ projector and the layer-domain Gram matrix
is diagonal; with unit-Frobenius normalization this means
$\W\herm\W=\tfrac{1}{r}\mat{I}_r$.
This is a property of these candidate constructions, not a general
\gls{ncb} requirement. The leakage-based (\gls{gevd}) reference differs: its generalized eigenvectors are
$\Rl$-orthogonal rather than Euclidean-orthogonal, and we retain them in this
native form following the generalized-eigenvector construction motivated by the
leakage-based literature~\cite{sadek2007slnr,lee2009uplink}. As reported in
Section~\ref{sec:methodology}, this native implementation also outperformed its
Euclidean-orthogonalized control and therefore provides the stronger \gls{gevd} reference for
the main comparison.

1) Serving-only \gls{svd}. Let
$\Rs=\sum_{i=1}^{\Nt}\gamma_i\,\vect{u}^{\mathrm{s}}_i(\vect{u}^{\mathrm{s}}_i)\herm$
be an eigendecomposition. Ignoring leakage, its eigenvectors give the basis
\begin{equation}
  \label{eq:svd}
  \mat{U}_{\mathrm{SVD}} \;=\; [\vect{u}^{\mathrm{s}}_1,\dots,\vect{u}^{\mathrm{s}}_{\Nt}] ,
\end{equation}
whose columns are the right singular vectors of the stacked serving-channel
estimates over the subband, scaled by $1/\sqrt{|\mathcal{N}_b|}$. They need not
be the right singular vectors of each individual subcarrier channel. The \gls{gnb}
selects the subset appropriate for its chosen rank through the \gls{sri}. This basis is
serving-signal-maximizing but blind to the interference
the \gls{ue} causes.

2) The loaded \gls{slnr}-type objective and its multi-layer degeneracy.
The reference distributed interference-aware criterion is the aggregate
signal-to-leakage ratio with the robustness loading of \eqref{eq:Rl}. For $r$
retained layers it is
\begin{equation}
  \label{eq:slnr}
  \max_{\W=[\vect{u}_1,\dots,\vect{u}_r],\,\frob{\W}=1}\
  \frac{\sum_{\ell=1}^{r}q_{\mathrm{s},\ell}}
       {\sum_{\ell=1}^{r}q_{\mathrm{l},\ell}}.
\end{equation}
For a single layer ($r=1$) its maximizer is the dominant generalized eigenvector
$\vect{v}_1$ of $(\Rs,\Rl)$, i.e.\
$\vect{v}_1=\arg\max_{\vect{w}}\ \vect{w}\herm\Rs\vect{w}/\vect{w}\herm\Rl\vect{w}$,
attaining the largest generalized eigenvalue $\mu_1$. For $r>1$, however, maximizing
\eqref{eq:slnr} does not produce a genuine $r$-layer precoder. For nonzero columns and positive-definite $\Rl$, the mediant
inequality gives
\begin{equation}
  \label{eq:mediant}
  \frac{\sum_{\ell}q_{\mathrm{s},\ell}}{\sum_{\ell}q_{\mathrm{l},\ell}}
  \;\le\; \max_{\ell}\frac{q_{\mathrm{s},\ell}}{q_{\mathrm{l},\ell}}
  \;\le\; \mu_1,
\end{equation}
where zero columns are omitted from the individual quotients. Equality holds
when all Frobenius energy is placed in the dominant generalized
eigenspace; when $\mu_1$ is simple this means the single direction $\vect{v}_1$
(e.g., with the remaining columns zero). Over the feasible set $\{\W:\frob{\W}=1\}$,
whose columns are otherwise unconstrained (they may be zero, parallel, or of unequal
norm), the maximum of \eqref{eq:slnr} is thus $\mu_1$. For the generic case of a
simple largest eigenvalue, its maximizers are rank one; a repeated largest
eigenvalue permits higher rank only within the tied dominant eigenspace. Thus, in
the generic case, the unconstrained multi-layer objective
collapses to rank one: it concentrates all power on the dominant
leakage-suppressing direction and leaves the other layers empty. A naive ``max-\gls{slnr}''
rule is thus unusable as a multi-layer precoder. A genuine rank-$r$ solution requires
imposing additional structure (e.g., orthogonal, equal-power layers) that forces power
onto $r$ distinct directions.

3) Leakage-based (\gls{gevd}) precoding. A common way to obtain usable candidate
directions from this objective is to use the generalized eigenvectors of $(\Rs,\Rl)$
and distribute power across the subset selected by the \gls{gnb}, rather than
optimizing \eqref{eq:slnr} freely. Leakage-based generalized-eigenvector
precoding originated in the multiuser downlink~\cite{sadek2007slnr} and was
subsequently developed for decentralized multicell uplink transmission using
locally obtainable desired- and generated-interference \gls{csi}~\cite{lee2009uplink}.
We use that classical uplink construction as the reference, while embedding its
sounded directions in the \gls{nr} rank, layer, and link-adaptation loop defined
here. Let $(\mu_i,\vect{v}_i)$ solve the generalized eigenproblem
$\Rs\vect{v}=\mu\,\Rl\vect{v}$ with $\lVert\vect{v}_i\rVert=1$, and label the largest
generalized eigenpair $(\mu_1,\vect{v}_1)$ for reference; the ordering of the remaining
directions does not restrict \gls{sri} selection. The sounded direction set is
\begin{equation}
  \label{eq:gevd}
  \mat{U}_{\mathrm{GEVD}} \;=\; [\vect{v}_1,\dots,\vect{v}_{\Nt}] ,
\end{equation}
with equal power per \gls{sri}-selected layer. Its best single direction exactly
maximizes the loaded quotient \eqref{eq:slnr} for $r=1$ and is the canonical
multi-layer leakage-based construction associated with
\eqref{eq:slnr}. It is not its exact maximizer under an orthogonal-layer constraint, but a
standard way to obtain a usable rank-$r$ precoder from it, and we adopt it as the \gls{slnr}
representative throughout. Its columns $\{\vect{v}_i\}$ are $\Rl$-orthogonal but not
Euclidean-orthonormal, so the native multi-layer \gls{gevd} precoder has a different
layer-domain Gram structure from the orthonormal candidates.

\gls{svd} and \gls{gevd} represent distinct signal-versus-leakage design choices: \gls{svd} maximizes
served-signal power irrespective of leakage, whereas \gls{gevd} adopts leakage-directed
generalized-eigenvector geometry. We retain \gls{gevd} as a separate reference and evaluate
whether the served-throughput map $\Phi$ of \eqref{eq:rate} is maximized away from this
fixed endpoint once rank/\gls{mcs} selection, quantization, and \gls{mmse} reception are accounted
for. Section~\ref{sec:method} defines two \gls{svd}-anchored diagnostic families for probing
that question; they are not interpolation paths to native \gls{gevd}.

%% file: sections/proposed_method.tex
\section{PROBING THE SIGNAL--LEAKAGE OPERATING POINT}
\label{sec:method}

The serving-only \gls{svd} basis \eqref{eq:svd} ignores leakage, whereas the
loaded \gls{gevd} basis \eqref{eq:gevd} balances signal and leakage through a
generalized eigenproblem. To examine alternative local design choices, we use
an Affine family with weight $\alphaaff\in[0,1]$ and a Whitened family with
exponent $\betawh\in[0,1]$. Both recover \gls{svd} at one endpoint. Decreasing
$\alphaaff$ increases the relative leakage penalty in Affine; increasing
$\betawh$ increases the whitening exponent. These parameters reweight the
covariances, but need not monotonically reduce transmitted leakage or improve
throughput after receiver-driven rank and \gls{sri} selection. The families do
not generally interpolate to native \gls{gevd}, which remains a separate
reference. We evaluate one fixed setting per family, rather than searching for
an optimal parameter or implementing an adaptive policy.

Throughout, $\Rs$ and $\Rl$ are those of Section~\ref{sec:problem}. We assume
$\Tr(\Rs)>0$ and positive loading $\eta>0$, so that $\Rl$ is positive definite
and the normalizations and inverse powers are well defined. Each construction
returns an orthonormal basis; the \gls{gnb} selects $r$ sounded directions.
At full rank, all such bases yield
$\W\W\herm=\mat{I}_{\Nt}/\Nt$ and therefore identical aggregate signal and
leakage powers for fixed channels and transmit power. Differences between these
bases must consequently be interpreted through the selected subspace, layer
channels, and receiver decisions, rather than as an unconditional ordering of
radiated leakage.

\subsection{AFFINE OPERATING POINT}
\label{sec:method:affine}

The first construction combines the two covariances additively. With $\Rs$ and
$\Rl$ each normalized to unit Frobenius norm so that $\alphaaff$ trades signal against
leakage on a common scale,
\begin{equation}
  \label{eq:affine}
  \mat{C}_{\mathrm{aff}}(\alphaaff) \;=\;
    \alphaaff\,\frac{\Rs}{\frob{\Rs}} \;-\;
    (1-\alphaaff)\,\frac{\Rl}{\frob{\Rl}} ,
\end{equation}
and the precoder collects the eigenvectors of
$\mat{C}_{\mathrm{aff}}(\alphaaff)$. At $\alphaaff=1$ the construction reduces
to the \gls{svd} basis \eqref{eq:svd}. Decreasing $\alphaaff$ increases the
relative penalty on the normalized leakage quadratic in this Hermitian matrix.
The weight therefore controls the candidate basis; the leakage of the
transmitted subset also depends on the receiver's \gls{sri} decision.

\subsection{WHITENED OPERATING POINT}
\label{sec:method:whitened}

The second construction reweights the intended covariance multiplicatively
using the leakage covariance,
\begin{equation}
  \label{eq:whitened}
  \mat{C}_{\mathrm{wh}}(\betawh) \;=\;
  \Rl^{-\betawh/2}\,\Rs\,\Rl^{-\betawh/2} ,
\end{equation}
whose eigenvectors form the sounded precoder basis. The matrix
power $\Rl^{-\betawh/2}$ is evaluated from the eigendecomposition of $\Rl$; the
loading in \eqref{eq:Rl} supplies numerical invertibility. At $\betawh=0$ this
reduces to the \gls{svd} basis; at $\betawh=1$ it is the conventional symmetric
whitening $\Rl^{-1/2}\Rs\,\Rl^{-1/2}$. At this endpoint, its eigenvectors
$\{\vect{u}_i\}$ are related to the
generalized eigenvectors $\{\vect{v}_i\}$ of $(\Rs,\Rl)$ in \eqref{eq:gevd} by the
whitening map $\vect{u}_i=\Rl^{1/2}\vect{v}_i$ (up to normalization). Used
directly as the transmit precoder, as we do here, the $\{\vect{u}_i\}$ are
Euclidean-orthonormal and, in general, a distinct precoder from \gls{gevd}, which
transmits $\{\vect{v}_i\}$. The directions can coincide in special cases,
including a common eigenbasis of $\Rs$ and $\Rl$; scalar $\Rl$ is one such case.
In general, the $\Rl^{1/2}$ transform changes the transmitted directions.
Increasing $\betawh$ increases the relative scaling between leakage eigenmodes
inside the covariance transformation. Because we transmit its eigenvectors
without inverse mapping, this does not by itself establish an ordering of
physical leakage. Whitened is an alternative local basis construction whose
operational effect is evaluated through the complete transmission loop.

\subsection{REVERSION UNDER VANISHING LEAKAGE}
\label{sec:method:reversion}

As measured leakage vanishes, $\Rl^{0}\to\mat{0}$ and
$\Rl\to\eta\,(\Tr(\Rs)/\Nt)\,\mat{I}=c\,\mat{I}$ with $c>0$.
For $\alphaaff>0$, substituting into \eqref{eq:affine} gives
$\mat{C}_{\mathrm{aff}}=\alphaaff\Rs/\frob{\Rs}
-(1-\alphaaff)\mat{I}/\sqrt{\Nt}$, which has the eigenspaces of $\Rs$.
At $\alphaaff=0$ the matrix is proportional to the identity and does not
specify a serving-channel basis. Substituting into \eqref{eq:whitened} gives
$\mat{C}_{\mathrm{wh}}=c^{-\betawh}\Rs$. Native \gls{gevd} likewise reduces to
an eigenbasis of $\Rs$ in this limit. Thus, all three leakage-aware rules can
recover the serving-only eigenspaces at zero leakage, subject to consistent
basis selection within repeated eigenspaces.

For small nonzero leakage, proximity of individual directions to the serving-only
basis depends on the anisotropic perturbation relative to the serving eigenvalue
gaps. This limiting argument establishes neither a throughput guarantee nor a
uniform robustness ordering between the families and \gls{gevd}. The common
loading parameter also changes the response of \gls{gevd}; it is held fixed in
this comparison. The additional family parameters provide other ways to vary
the candidate basis. Their value under finite leakage is an empirical question
addressed at the fixed settings in Section~\ref{sec:results}.

\subsection{SUMMARY AND COMPLEXITY}
\label{sec:method:summary}

Table~\ref{tab:schemes} summarizes the reference points and diagnostic paths on the
signal-versus-leakage spectrum. All are computed per subband from the same two
covariances using a constant number of $\Nt\times\Nt$ matrix factorizations, with complexity
$\mathcal{O}(\Nt^{3})$ per subband at the \gls{ue}, and require no inter-node information
exchange and no transmit-precoder feedback. Unless stated otherwise we use
$\alphaaff=\tfrac12$, $\betawh=1$, and $\eta=10^{-2}$. These parameter values
produce the evaluated Affine midpoint and conventional symmetric-whitening
operator, respectively; they are not tuned per scenario and do not imply
equivalent suppression across the families. Moreover,
by Section~\ref{sec:method}-\ref{sec:method:reversion}, both constructions approach the
serving-only basis in the vanishing-leakage limit. This single fixed
point is used as a diagnostic counterexample to the claim that native \gls{gevd}
is uniformly preferable; it identifies neither optimal parameter value
nor a condition-adaptive mapping. Learning or deriving that mapping is
left to future work.

\begin{table}[t]
\centering
\caption{Evaluated reciprocity precoders}
\label{tab:schemes}
\small
\begin{tabular}{@{}lll@{}}
\hline
Precoder & Basis (eigenvectors of) & Leakage use \\
\hline
SVD       & $\Rs$ & none \\
GEVD      & gen.\ eig.\ of $(\Rs,\Rl)$ & fixed (loaded quotient) \\
Affine    & $\mat{C}_{\mathrm{aff}}(\alphaaff)$ & tunable ($\alphaaff$) \\
Whitened  & $\mat{C}_{\mathrm{wh}}(\betawh)$ & tunable ($\betawh$) \\
\hline
\end{tabular}
\end{table}

%% file: sections/simulation_methodology.tex
\section{SIMULATION METHODOLOGY}
\label{sec:methodology}

\subsection{SYSTEM-LEVEL SIMULATOR AND CHANNEL MODEL}

We evaluate the precoders in a dynamic, \gls{fiveg} \gls{nr} \gls{phy}-based system-level simulator that
realizes the modeled uplink signaling loop of Section~\ref{sec:sysmodel}-\ref{sec:sysmodel:flow}: periodic \gls{csirs} and its
reciprocity-based estimation, \gls{ue} precoding, precoded \gls{srs} transmission, \gls{gnb} rank/\gls{sri}/\gls{mcs}
selection, \gls{pusch} with \gls{dmrs}, and \gls{mmse} detection. Propagation follows the \gls{3gpp}
\gls{tr}~38.901 geometry-based stochastic channel model~\cite{3gpp38901}, with
time evolution corresponding to a \gls{ue} speed of $0.3$\,km/h so that channel aging between
reference-signal acquisition and transmission is included. \Gls{ftp} Model~1 (FTP-1) traffic generates
bursty, finite-buffer loads; each \gls{ue} is served only when it
has data, and the offered load is swept to trace the throughput--load curve.

\subsection{DEPLOYMENT SCENARIOS}

To test whether the conclusions are deployment-dependent, we consider six scenarios
spanning outdoor macro/micro and indoor factory environments (Table~\ref{tab:scenarios}).
The outdoor scenarios use a $7$-site, three-sector hexagonal layout ($21$ cells) with
$200$ \glspl{ue}. All \glspl{ue} in these scenarios represent outdoor \gls{cpe}
deployments. The \gls{inf}
scenarios use the TR~38.901 layout with $100$ \glspl{ue}. The
\gls{isd} is varied to span interference-limited (dense) to
noise-limited (sparse) regimes.

\begin{table}[t]
\centering
\caption{Deployment scenarios (TR 38.901)}
\label{tab:scenarios}
\small
\begin{tabular}{@{}llll@{}}
\hline
Scenario & Environment & ISD & UEs \\
\hline
UMi-100 & Urban Micro            & $100$\,m & $200$ \\
UMi-200 & Urban Micro            & $200$\,m & $200$ \\
UMa-200 & Urban Macro            & $200$\,m & $200$ \\
UMa-500 & Urban Macro            & $500$\,m & $200$ \\
InF-SH  & Indoor Factory, \gls{sh} & - & $100$ \\
InF-DH  & Indoor Factory, \gls{dh}  & - & $100$ \\
\hline
\end{tabular}
\end{table}

\subsection{RADIO AND LINK CONFIGURATION}

Table~\ref{tab:simparams} lists the common parameters. Each \gls{gnb} uses an
$\Nr=8$-port dual-polarized array: the $[2,2,2]$ configuration comprises a
$2{\times}2$ spatial-port arrangement with two polarizations, $0.5\lambda$
horizontal and $0.8\lambda$ vertical antenna-element separation, and
$4{\times}1$ subarray virtualization per port. Each \gls{ue} has four
dual-polarized antenna elements ($\Nt=8$) arranged as a uniform linear array
with $0.5\lambda$ element separation. The carrier is at $3.5$\,GHz with a
$20$\,MHz system bandwidth, $30$\,kHz subcarrier spacing, wideband scheduling
over the full $20$\,MHz, and a \gls{tdd} pattern with seven uplink slots per
period. The \gls{ue} precoder is applied per subband; the \gls{gnb} selects transmission rank
(up to $\Nt$), \gls{srs} ports (\gls{sri}), and \gls{mcs} from the sounded precoded channel, and detects
\gls{pusch} with an \gls{mmse} receiver whose interference-plus-noise covariance is estimated
from \gls{dmrs}. Up to four \glspl{ue} are co-scheduled per cell using \gls{mumimo} transmission.
The \gls{csirs} and \gls{srs}
channel estimates that drive the precoder and its sounding, and the \gls{dmrs}-based
channel estimate used for \gls{pusch} detection, are all practical (non-ideal); the \gls{mmse}
interference-plus-noise covariance is likewise estimated from \gls{dmrs} residuals. Non-serving
\gls{csirs} is admitted by the selection rule of Section~\ref{sec:sysmodel}-\ref{sec:sysmodel:csirs}. Results are
averaged over $25$ independent network realizations (drops) per load point.
The served-traffic load axis is reported per \gls{trp}; user-throughput
statistics are reported per \gls{ue}. \Gls{olla} is enabled.

\begin{table}[t]
\centering
\caption{Common simulation parameters}
\label{tab:simparams}
\footnotesize
\begin{tabular}{@{}l p{0.60\columnwidth}@{}}
\hline
Parameter & Value \\
\hline
Carrier frequency & $3.5$\,GHz \\
Bandwidth & $20$\,MHz system and scheduled (wideband) \\
Subcarrier spacing & $30$\,kHz \\
Duplex / slot pattern & TDD, DDDUUUUUUU ($3$D:$7$U) \\
gNB array & $8$ ports, dual-pol $[2,2,2]$; $0.5\lambda$ horizontal and $0.8\lambda$ vertical element separation; $4{\times}1$ subarray virtualization per port; $10^\circ$ downtilt; 3GPP element \\
UE antennas & $\Nt=8$ (four dual-pol elements in a $0.5\lambda$-spaced linear array) \\
UE speed & $0.3$\,km/h (slow channel aging included) \\
gNB / UE transmit power & $44$\,dBm / $23$\,dBm \\
Noise figure & gNB (UL receiver) $5$\,dB; UE (DL CSI-RS) $7$\,dB \\
Precoding granularity & per subband ($4$ PRB), rank $r\le\Nt$ \\
Rank/SRI/MCS & receiver-selected, $r\in\{1,\dots,8\}$ \\
Receiver & linear MMSE (interference-plus-noise covariance estimated from DMRS) \\
MU-MIMO & up to $4$ co-scheduled UEs/cell \\
CSI-RS & period $10$ slots\\
SRS & period $10$ slots\\
Non-serving CSI-RS & pathloss-based \\
Channel estimation & practical CSI-RS / SRS / DMRS \\
Traffic model & FTP-1 (finite buffer)\\
Link adaptation & OLLA enabled\\
Precoder parameters & $\alphaaff=1/2$, $\betawh=1$, $\eta=10^{-2}$\\
Power control & 3GPP open-loop \\
Drops per load point & $25$ \\
\hline
\end{tabular}
\end{table}

\subsection{COMPARED PRECODERS AND METRICS}

We compare the four precoders of Table~\ref{tab:schemes}: \gls{svd} (serving-only baseline),
\gls{gevd} (\gls{slnr}/leakage-based reference), and the Affine and Whitened operating points
(at $\alphaaff=\tfrac12$ and $\betawh=1$, respectively). The purpose
of this comparison is not to identify a universally preferred formula, but to test
whether native \gls{gevd} remains the right fixed operating point and whether explicit
control of suppression strength is needed across interference regimes. To compare schemes at a common, physically meaningful
operating point rather than at a common offered load, we report user throughput at a
fixed \gls{ru}, interpolated per scheme from its throughput--\gls{ru} curve. The \gls{ru}
is the fraction of time-frequency resources that the cell occupies. We report the
mean \gls{ue} throughput at \gls{ru}~$=50\%$ (moderate load) and both mean
and $5$th-percentile (cell-edge) throughput at \gls{ru}~$=70\%$ (high load),
normalized to the corresponding \gls{svd} value. Thus, a table entry of $119$
means $1.19$ times the baseline throughput, or a $19\%$ gain. Matching \gls{ru}
can correspond to different offered loads across schemes; these tables compare
performance at equal resource occupancy, not equal offered traffic.
Interpolation is performed only within the simulated support of each scheme's
throughput--\gls{ru} curve; no values beyond saturation are extrapolated.

For the \gls{gevd} reference, we also evaluated a control in which the generalized
eigenvector basis was Euclidean-orthogonalized by \gls{qr} before \gls{sri} selection.
The native \gls{gevd} implementation consistently produced higher served throughput than
this orthogonalized variant across the evaluated scenarios. We therefore report native
\gls{gevd} in the main comparison: it is the stronger \gls{gevd} implementation and consequently
the more conservative reference against which to assess the weighted diagnostic paths.

\subsection{MODELING ASSUMPTIONS}

Three simplifications should be kept in mind. First, \gls{tdd} reciprocity is assumed
perfect; residual antenna-calibration error is not modeled. Second, the non-serving
channels are estimated from neighbor \gls{csirs} selected using pathloss, which abstracts
the practical configuration and acquisition of neighbor references. Third,
results are reported for the fixed family parameters
$\alphaaff=\tfrac12$ and $\betawh=1$. The tables
contain empirical averages over $25$ independent drops per load point; no
inferential significance is claimed for differences of only a few percentage
points. The interpretation below rests on the larger, consistently patterned
outdoor/indoor reversal rather than on a one-point scheme ordering.

%% file: sections/results.tex
\section{RESULTS}
\label{sec:results}

We first examine the throughput--load behavior in detail for a dense urban deployment,
then show that the qualitative picture changes with deployment density and environment,
and finally use the contrast across all six scenarios to identify the missing
system-design capability.

\subsection{DENSE URBAN: WHERE SUPPRESSION PAYS OFF}
\label{sec:results:dense}

\begin{figure}[t]
  \centering
  \includegraphics[width=\columnwidth]{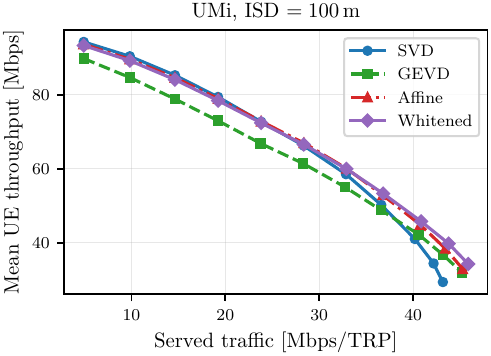}
  \caption{Mean UE throughput versus served traffic, UMi-100 (dense urban). The
  schemes have similar throughput at light load and separate as the network
  becomes interference-limited.}
  \label{fig:umi100_mean}
\end{figure}

Fig.~\ref{fig:umi100_mean} shows the mean \gls{ue} throughput versus served traffic for the
dense UMi-100 scenario. At light load all four schemes deliver similar
throughput: with little simultaneous transmission, generated interference has
little effect even though the channel-based precoders themselves need not
coincide. As the load grows and the network becomes interference-limited, the curves
separate: the Affine and Whitened operating points sustain higher throughput and extend
the served-traffic range beyond where \gls{svd} saturates, while the \gls{slnr}/\gls{gevd} precoder trails
them and, at moderate load, briefly dips below \gls{svd}.

\begin{figure}[t]
  \centering
  \includegraphics[width=\columnwidth]{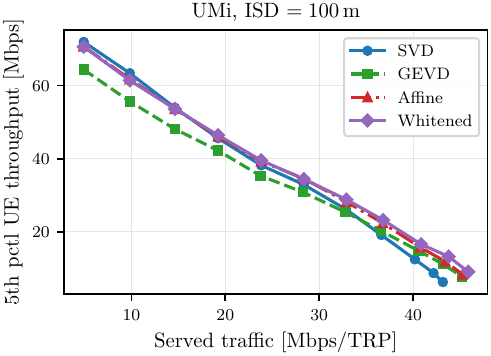}
  \caption{Cell-edge ($5$th-percentile) UE throughput versus served traffic, UMi-100.
  Transmit-side suppression benefits the worst-served users most.}
  \label{fig:umi100_p5}
\end{figure}

\begin{figure}[t]
  \centering
  \includegraphics[width=\columnwidth]{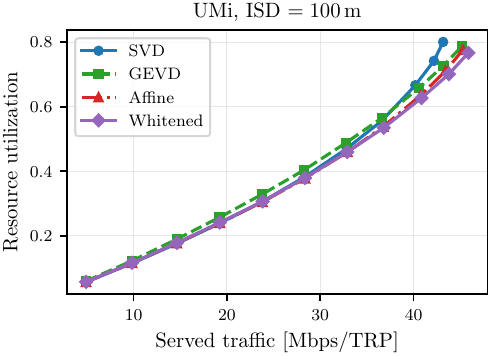}
  \caption{Resource utilization versus served traffic, UMi-100. Affine and Whitened
  carry the same load with fewer resources at high load; GEVD needs more than SVD at
  moderate load.}
  \label{fig:umi100_ru}
\end{figure}

The separation is far larger at the cell edge (Fig.~\ref{fig:umi100_p5}): the
interference the \glspl{ue} suppress is precisely what limits the worst-served users, so
transmit-side suppression benefits them most, with Whitened among the strongest
cell-edge performers over the evaluated range. Fig.~\ref{fig:umi100_ru} shows the mechanism from the
resource-utilization angle: to carry the same served traffic, the Affine and Whitened
precoders occupy fewer time-frequency resources than \gls{svd} at high load, i.e.\ they are
more spectrally efficient, whereas \gls{gevd} requires more resources than \gls{svd} at
moderate load, which is consistent with over-suppression.

\subsection{SPARSE MACRO: WHERE AGGRESSIVE SUPPRESSION DOES NOT PAY OFF}
\label{sec:results:sparse}

\begin{figure}[t]
  \centering
  \includegraphics[width=\columnwidth]{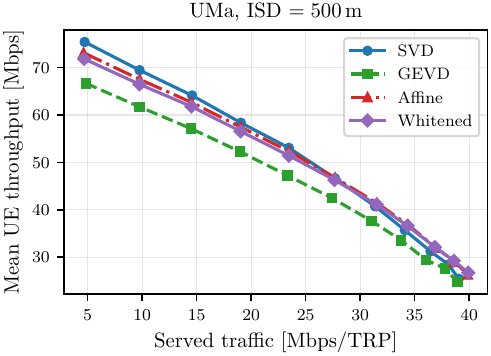}
  \caption{Mean UE throughput versus served traffic, UMa-500 (sparse macro). The
  loaded GEVD precoder falls below the interference-agnostic SVD; the weighted alternative
  operating points remain close to it.}
  \label{fig:uma500_mean}
\end{figure}

\begin{figure}[t]
  \centering
  \includegraphics[width=\columnwidth]{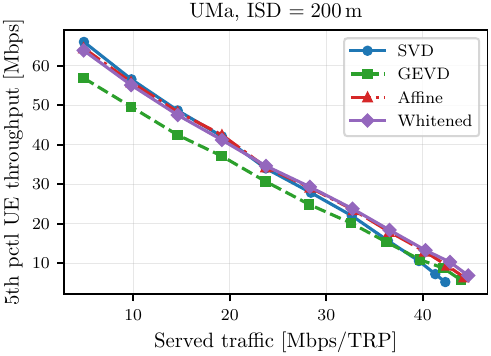}
  \caption{Cell-edge UE throughput versus served traffic, UMa-200 (interference-limited
  macro). The alternative operating points recover large cell-edge gains that GEVD does
  not.}
  \label{fig:uma200_p5}
\end{figure}

As the deployment becomes sparser and more noise-limited, there is less interference to
suppress, so the desired-signal cost of aggressive suppression can outweigh its
interference-reduction benefit.
Fig.~\ref{fig:uma500_mean} shows the mean throughput for the sparse UMa-500 scenario.
Here the \gls{slnr}/\gls{gevd} precoder falls below the interference-agnostic \gls{svd} across
essentially the whole load range. At $70\%$ resource utilization it loses
$8\%$ mean and $12\%$ cell-edge throughput relative to \gls{svd}. This is consistent with the generalized-eigenvector geometry
sacrificing serving-link gain to suppress interference that is weak and partly
handled by the \gls{mmse} receiver. The Affine and Whitened precoders, at the fixed evaluated setting,
instead track \gls{svd} closely. They are at or above it across most of the range and at
most $2\%$ below at moderate load, recovering a small gain only where residual
interference remains. The macro interference-limited case (UMa-200,
Fig.~\ref{fig:uma200_p5}) restores large cell-edge gains for the alternative operating
points ($+32$--$36\%$) while \gls{gevd} barely improves on \gls{svd} ($+6\%$).

\subsection{INDOOR FACTORY: HIGH INTERFERENCE}
\label{sec:results:indoor}

\begin{figure}[t]
  \centering
  \includegraphics[width=\columnwidth]{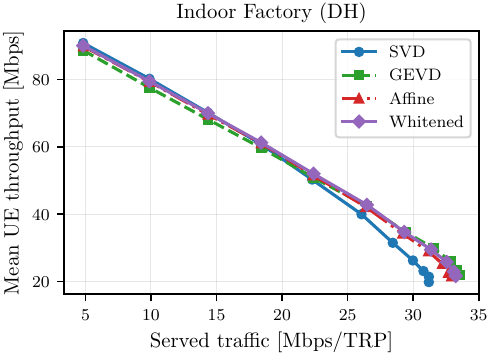}
  \caption{Mean UE throughput versus served traffic, InF-DH (indoor factory, dense).
  All evaluated leakage-aware schemes improve the reported high-load mean;
  Whitened approaches
  GEVD in mean throughput without its larger outdoor losses.}
  \label{fig:indh_mean}
\end{figure}

In the indoor-factory deployments, dense reuse produces strong inter-cell interference
even at moderate load, the regime in which leakage suppression is most valuable.
Fig.~\ref{fig:indh_mean} shows the mean throughput for InF-DH: all three interference-aware
precoders gain substantially over \gls{svd} at $70\%$ resource utilization
($+23$--$28\%$), and here, unlike outdoors, \gls{gevd}
is competitive, since strong interference makes even aggressive suppression worthwhile.
Notably, the Whitened precoder remains close to \gls{gevd} in mean throughput while staying
near \gls{svd} in the weak-interference outdoor cases.

\subsection{WHAT THE SCENARIO DEPENDENCE REVEALS}
\label{sec:results:summary}

Table~\ref{tab:gains_ru70} reports mean and cell-edge throughput at high load
(\gls{ru}~$=70\%$), and Table~\ref{tab:gains_ru50} the mean at moderate load (\gls{ru}~$=50\%$), both
normalized to \gls{svd}, for all six scenarios. The comparison reveals three aspects of the
same design insight.

The preferred suppression strength changes with the interference regime.
In all four outdoor scenarios the Affine and Whitened precoders deliver the largest
mean and cell-edge throughput, with mean gains of $+16$--$19\%$ in dense urban and
cell-edge gains up to $+51\%$. Indoors, where interference is strong, \gls{gevd} becomes
competitive: it is tied-best or best for indoor mean ($+28$--$31\%$) and highest for
indoor cell-edge ($+66$--$74\%$), with Whitened a few points behind ($+54$--$68\%$).
Thus, the aggressive \gls{gevd} endpoint is useful rather than intrinsically flawed, but its
benefit is conditional on sufficiently strong interference.

The fixed loaded \gls{gevd} reference is not uniformly preferable. Although it
is motivated by the leakage-based criterion, \gls{gevd} trails the alternative
operating points in every outdoor scenario and can be worse than plain \gls{svd}: it
loses $8\%$ mean and $12\%$ cell-edge in sparse UMa-500 at high load, and $5$--$10\%$ at
moderate load in every outdoor scenario (Table~\ref{tab:gains_ru50}). Only in the
strong-interference indoor deployments does its aggressive suppression consistently pay
off.

The evaluated alternatives limit losses where interference is weak. At
moderate load the Affine and Whitened schemes fall at most $2\%$ below \gls{svd} (Whitened,
UMa-500) and typically match or exceed it, so this fixed setting avoids the larger
losses seen for \gls{gevd} in the evaluated weak-interference cases.

\begin{table}[t]
\centering
\caption{Throughput at RU $=70\%$, relative to SVD ($\%$)}
\label{tab:gains_ru70}
\footnotesize
\setlength{\tabcolsep}{4pt}
\begin{tabular}{@{}lcccccc@{}}
\hline
 & \multicolumn{3}{c}{Mean} & \multicolumn{3}{c}{Cell-edge (5th pctl)} \\
\cmidrule(lr){2-4}\cmidrule(lr){5-7}
Scenario & GEVD & Aff. & Whit. & GEVD & Aff. & Whit. \\
\hline
UMi-100 & 108 & 116 & \textbf{119} & 131 & 142 & \textbf{151} \\
UMi-200 & 101 & 110 & \textbf{112} & 126 & 139 & \textbf{149} \\
UMa-200 & 104 & 114 & \textbf{116} & 106 & 132 & \textbf{136} \\
UMa-500 &  92 & \textbf{104} & 103 &  88 & \textbf{122} & 115 \\
InF-SH  & \textbf{131} & 126 & \textbf{131} & \textbf{174} & 158 & 168 \\
InF-DH  & \textbf{128} & 123 & 127 & \textbf{166} & 144 & 154 \\
\hline
\end{tabular}
\end{table}

\begin{table}[t]
\centering
\caption{Mean throughput at RU $=50\%$, relative to SVD ($\%$)}
\label{tab:gains_ru50}
\small
\begin{tabular}{@{}lccc@{}}
\hline
Scenario & GEVD & Affine & Whitened \\
\hline
UMi-100 &  95 & \textbf{104} & \textbf{104} \\
UMi-200 &  94 & \textbf{102} & \textbf{102} \\
UMa-200 &  93 & \textbf{103} & \textbf{103} \\
UMa-500 &  90 & \textbf{100} &  98 \\
InF-SH  & 107 & 106 & \textbf{109} \\
InF-DH  & 108 & 107 & \textbf{109} \\
\hline
\end{tabular}
\end{table}

\subsection{DISCUSSION}
\label{sec:results:discussion}

The results answer the paper's central falsification question in the negative:
under the evaluated transmission constraints, the canonical \gls{slnr}/\gls{gevd}
precoder is not uniformly best among the evaluated local rules. It is beaten
by regularized alternative operating points in all four
outdoor scenarios, and it can underperform even the interference-agnostic \gls{svd} wherever
interference is weak, whether at moderate load or in sparse deployments. Only in the
strong-interference indoor deployments is its aggressive suppression consistently
worthwhile. This behavior is consistent with aggressive transmit-side suppression
trading away desired-signal power within a transmission loop that already includes
\gls{mmse} reception, receiver-driven rank selection, and discrete \gls{mcs} adaptation.
The fact that \gls{gevd} is strongest in the indoor cases but harmful in weak-interference
cases is central to the interpretation: the evaluated loaded \gls{gevd} point is not uniformly preferable
across these conditions. The results support exposing suppression strength as a controllable
quantity and permit reversion toward serving-signal-maximizing transmission as measured leakage
weakens. The \gls{gevd} results refer specifically to the canonical native,
$\Rl$-orthogonal multi-layer construction evaluated here. A \gls{qr}-orthogonalized control
did not recover the performance gap; it instead produced lower served throughput than
native \gls{gevd} across the evaluated scenarios. This shows that the particular \gls{qr} control does not recover the gap.
Because \gls{qr} changes the candidate directions and depends on their ordering,
it does not isolate layer orthogonality as a causal factor. Rank, layer
conditioning, loading, and receiver processing remain coupled explanations
that would require separate ablations.

We adopt the generalized-eigenvector precoder \eqref{eq:gevd} as the loaded
\gls{slnr}-type representative because it is the canonical leakage-based
construction and exactly maximizes the paper's loaded quotient for a single
layer~\cite{sadek2007slnr}; multi-stream \gls{slnr} admits other formulations, but the
multi-layer results concern this canonical construction rather than an exact constrained
\gls{slnr} optimum. Affine and Whitened should therefore be read as diagnostic evidence, not
as claims of a universally optimal replacement. Their shared success outdoors despite
their different algebra, together with \gls{gevd}'s recovery indoors, indicates that the
important design degree of freedom is condition-dependent suppression strength. Which
mapping from measured conditions to that operating point is best remains open. More
fundamentally, these results motivate follow-up studies that formulate distributed
uplink-precoder optimality directly for multicell served throughput: what local channel
and interference statistics are sufficient and how receiver and link adaptation should
enter the objective.

\subsection{SCOPE AND LIMITATIONS}
\label{sec:results:limitations}

Four qualifications bound the conclusions. Results concern the native
generalized-eigenvector construction, not every constrained multi-stream
\gls{slnr} formulation. The fixed linear \gls{mmse} receiver is part of the
target loop; receiver sensitivity is not studied. The reported values are
empirical summaries over $25$ drops and remain specific to the evaluated
scenarios, traffic, and link adaptation. Confidence intervals are not reported;
small differences and rounded ties should not be read as statistically resolved
rankings. Finally, the algebraically distinct
Affine and Whitened probes, together with the weaker \gls{qr}-orthogonalized
\gls{gevd} control, support but do not uniquely prove the suppression-strength
interpretation.

%% file: sections/conclusion.tex
\section{CONCLUSION}
\label{sec:conclusion}

We tested whether the canonical distributed \gls{slnr}/\gls{gevd} construction
remains uniformly preferable in a \gls{fiveg} \gls{nr} \gls{phy}-based uplink loop
across six deployments. It is not uniformly best among the evaluated local rules:
alternative signal-versus-leakage operating points outperform it in all four
outdoor scenarios, and \gls{gevd} can fall below serving-only \gls{svd} at moderate
load and in sparse deployments. Strong indoor interference reverses the ordering,
making \gls{gevd} competitive and strongest for cell-edge throughput. This is a
counterexample to fixed \gls{gevd} as a universal choice, not a claim that either
diagnostic family is globally optimal.

The reversal motivates condition-dependent control of the signal--leakage
tradeoff. At $70\%$ resource utilization, the fixed diagnostic settings yield
outdoor gains over \gls{svd} of up to $19\%$ in mean and $51\%$ in cell-edge
throughput. At moderate load they stay within about $2\%$ of \gls{svd} in the
evaluated weak-interference cases. Their agreement supports the design
direction rather than either formula as a universal replacement.

More broadly, an analytically motivated operating point need not maximize
served throughput once
sounding, rank, discrete link adaptation, and practical reception determine
served throughput. Follow-up work should therefore formulate distributed
multicell uplink-precoder optimality for served throughput and identify sufficient
local information. Higher mobility and imperfect reciprocity calibration remain important
extensions; channel aging at the mobility setting of
Section~\ref{sec:methodology} is already included here.